\documentclass[11pt]{article}
\usepackage[margin=1in]{geometry}
\usepackage{amsmath,amssymb,amsthm}
\usepackage{booktabs,multirow,graphicx,float}
\usepackage[T1]{fontenc}
\usepackage{lmodern}
\usepackage[hidelinks]{hyperref}
\usepackage[capitalize,noabbrev]{cleveref}
\newtheorem{theorem}{Theorem}[section]
\newtheorem{lemma}[theorem]{Lemma}
\newtheorem{proposition}[theorem]{Proposition}
\theoremstyle{definition}
\newtheorem{remark}[theorem]{Remark}
\theoremstyle{plain}
\title{Strategic Interventions in Metric-Based Voting}
\author{Eyal Briman$^{1}$ \and Bin Sun$^{2}$ \and Nimrod Talmon$^{1}$}
\date{\small $^{1}$Ben-Gurion University of the Negev, Israel\\
$^{2}$Clausthal University of Technology, Germany\\[4pt]
Full version of the paper accepted to AAMAS 2027}
\newcommand{\Voters}{\mathcal{N}}
\newcommand{\Metrics}{\mathcal{F}}
\newcommand{\Projects}{\mathcal{P}}
\newcommand{\val}{\mathsf{val}}
\newcommand{\imp}{\mathsf{imp}}
\newcommand{\score}{\mathbf{s}}
\newcommand{\target}{\mathbf{s}^{\star}}

\begin{document}
\maketitle
\begin{abstract}
Metric-based voting allows a group of agents to evaluate projects by reporting how much importance they assign to different metrics. The reports are aggregated into metric weights, which are then combined with the projects' metric values to determine their scores. This framework appears in settings such as participatory construction of composite indicators and blockchain-based public funding. We study how different interventions in this process can affect the resulting project scores. We formulate this question as an exact score-reachability problem and consider four types of intervention: choosing one agent's report, selecting the available metrics, replicating metrics, and modifying a profile subject to a budget. We analyze these problems for several natural report domains under coordinate-wise mean and median aggregation. Our results identify both tractable and computationally difficult cases and provide structural explanations for some of the differences between aggregation rules and report domains. We also examine limitations of value-blind, metric-wise aggregation and complement the theoretical analysis with synthetic and real-data experiments on unilateral report changes. Together, the results provide a computational perspective on the possibilities and limitations of intervention in metric-based collective decision making.
\end{abstract}

\section{Introduction}
Letting a panel weight a fixed set of metrics is a deployed practice in two communities. In composite-indicator construction, the OECD/JRC handbook lists \emph{budget allocation} as a standard participatory weighting method: each expert distributes a budget of points over the sub-indicators and the index weights are computed from these allocations~\cite{oecd2008handbook}, typically by averaging~\cite{greco2019composite}; the method was used for an Economic Freedom Index and for two European Commission indices~\cite{greco2019composite}. The OECD's Better Life Index opens the weights to the public: each user rates 11 dimensions of well-being from 0 to 5 and sees countries scored by these weights, and more than 130,000 users have shared theirs~\cite{balestra2018matters}. In blockchain retroactive funding, Optimism's Retro Funding~4 had 108 badgeholders select and weight 16 impact metrics that were pre-computed for 230 projects, and the ballots were public~\cite{oso2024ballotbox}; the following season replaced free weighting by a vote among a few pre-packaged weightings~\cite{oso2025s7}. Both settings share one abstraction. A public matrix records the value of every project on every metric; voters report importance weights over metrics; a coordinate-wise rule aggregates the reports; and each project's score is its value row weighted by the aggregate. AI benchmarks have the same structure: models are scored on many tasks, and the designer typically chooses the task weights arbitrarily~\cite{berriaud2026clone}. Metric-based voting lets a group choose them instead. We study the two coordinate-wise rules an index designer can pick. The mean is the rule deployed in composite indices~\cite{greco2019composite}. Median-based rules are a prominent alternative in the literature on strategyproof budget aggregation~\cite{freeman2021truthful,elkind2026settling}; Optimism used a renormalized per-project median of induced allocations in Round~4~\cite{optimism2024manual} (Remark~\ref{rem:median-order}). We instead compare mean and median aggregation of the metric weights themselves, in terms of what each allows an intervention to reach.

We ask, for each type of intervention, the \emph{exact score reachability} question: given a target score vector, can an intervention of the given type produce it? This question arises naturally in auditing and design. Given the public value matrix, the published scores, and the claimed rule, an auditor may ask whether the scores are consistent with the claimed metric set or a bounded correction of the recorded ballots. For example, if one ballot is disputed, can any admissible version of that ballot reproduce the published scores? A designer may ask whether a benchmark scorecard can be implemented at all. For unilateral report choice, we also study a behavioral objective: moving the collective score toward the score induced by the voter's truthful weights.

The outcome of such a system is shaped by four levers, each motivated by a feature of these procedures. The Retro Funding~4 voting client showed every badgeholder the allocation that would result if all others reported as they did~\cite{optimism2024client}, which is the effect of a single \emph{report}. The handbook recommends limiting budget allocation to 10--12 indicators~\cite{oecd2008handbook}, so \emph{which metrics are retained} is a design decision made before any vote. Retro Funding~4 offered logarithmic variants of three metrics, advised voters not to use both scales, and saw at least one of the linear and logarithmic gas-fee metrics on 94 of 108 ballots~\cite{oso2024rf4metrics,oso2024ballotbox}; these transformed columns illustrate \emph{replication}, for which we study the identical-column idealization. Finally, the public ballots allowed analysts to recompute the allocation for hypothetical sub-panels~\cite{oso2024ballotbox}, that is, to ask what a \emph{modified profile} would have produced.

Three findings organize the paper. Under the mean, choosing a report or modifying the profile within a budget is a linear program on the fractional and cumulative domains, and replication cannot change any score on the cumulative and plurality domains. Every hardness result shared by the two rules is proved with a single voter, for whom mean and median coincide; there the hardness comes from the combinatorial structure of the value matrix, not from the aggregation rule. Under the median, fractional report choice and profile modification remain polynomial-time solvable, and plurality reports collapse the aggregate to at most two supported metrics, making all four plurality interventions polynomial. In contrast, cumulative normalization makes all four median interventions NP-hard. Finally, reachability is not leverage: in our experiments the typical score gain available to one voter decreases with electorate size under both rules and is often zero on the discrete domains, even though beneficial deviations may still exist.
\paragraph{Contributions.}
(i)~A model of metric-based voting that is motivated by both deployed families, with four interventions.
(ii)~A complete classification of exact reachability over four report domains, two aggregators, and four interventions, together with structural explanations for the median column: achievable-median intervals and convex modification costs in the fractional domain, sparse support in the plurality domain, and normalization-induced hardness in the cumulative domain.
(iii)~Two short impossibility results showing that value-blind aggregation cannot always be welfare-optimal and that value-blind, metric-wise aggregation cannot be strategyproof under standard symmetry axioms.
(iv)~Experiments on synthetic and real data separating the complexity of exact reachability for report choice from the frequency and magnitude of attainable unilateral gains.

\section{Related Work}
\paragraph{Criteria weights and quantitative aggregation}
Weighted-sum models in multi-criteria decision analysis require explicit choices about criteria values and weight interpretation~\cite{keeney1993decisions,belton2002multiple,choo2000weights}. This literature largely concerns one decision maker, while composite-indicator research surveys participatory weighting, including budget allocation~\cite{oecd2008handbook,greco2019composite}. We aggregate several agents' weight reports with a fixed project-by-metric matrix. Quantitative relative-judgment aggregation also uses numerical reports, but with different inputs and outputs~\cite{xu2024aggregating}; representative metric selection seeks metrics representing a larger evaluation suite, rather than a prescribed downstream score~\cite{procaccia2025metritocracy}.
\paragraph{Linear social choice}
Linear social choice, introduced in the context of AI alignment, aggregates voters' rankings of alternatives, described by feature vectors, into a linear scoring function~\cite{ge2024axioms}. Baharav et al.~\cite{baharav2026mean} compare the mean of the voters' weight vectors with other averages in terms of proportionality. Chadwick et al.~\cite{chadwickrobustness} share our linear evaluation structure: fixed alternative features and individual feature weights. They study robustness to errors in these weights and whether aggregated rankings admit a single weight-vector representation. We aggregate weights directly, so our scores have such a representation by construction, and study the complexity of reaching prescribed scores through interventions.
\paragraph{Benchmark aggregation}
AI benchmarks combine the scores of a model on several tasks into one score. Berriaud and Wattenhofer~\cite{berriaud2026clone} design task weights that are robust to adding near-duplicate tasks, and Gordienko et al.~\cite{gordienko2026rig} study how many datasets a developer must train on to bring a model to the top of a leaderboard, under several rules including mean and median. We study task weights, or more generally metric weights, that are chosen by voters.
\paragraph{Retroactive funding}
Previous analyses of Optimism's retroactive funding consider voters who allocate funds to projects directly, and study strategyproofness, bribery, and control~\cite{briman2026optimism}, as well as collusion~\cite{yu2025retroactive}. We study voting on the metrics.
\paragraph{Budget and portioning aggregation}
Budget-proposal aggregation takes normalized nonnegative reports and returns a collective division. The literature studies truthful moving-phantom mechanisms~\cite{freeman2021truthful}, their social welfare~\cite{cembrano2026welfare}, coordinate-wise mean and median rules~\cite{elkind2026settling}, and experimental behavior under mean and normalized-median voting~\cite{puppe2021mean}. Our cumulative reports share this normalization but are intermediate weights applied to fixed project values. Our output is a project-score vector, and our coordinate-wise median is not renormalized, giving different reachability and strategic questions.
\paragraph{Ordered weighted averaging}
Mean and median are ordered-weighted-averaging (OWA) operators~\cite{yager1988owa}. OWA rules in social choice aggregate ordered satisfaction values for collective sets and multiwinner outcomes~\cite{elkind2015owa,skowron2016collective}; we aggregate each metric across voters. Our classification covers mean and median, but one-voter hardness extends to every per-coordinate OWA, since each returns the sole reported coordinate.
\paragraph{Strategic actions and complexity}
Manipulation, control, bribery, and cloning usually ask whether a designated candidate can win or improve~\cite{bartholdi1989computational,faliszewski2016control,elkind2012clone}, also for committees~\cite{faliszewski2017bribery} and participatory budgeting~\cite{faliszewski2025strength}. Our interventions instead ask whether a specified score vector can be reached. Hard worst cases can coexist with easy typical instances~\cite{procaccia2007junta,walsh2011barrier}, so we complement the classification with experiments.

\section{Model}\label{sec:model}
Let \(\Voters=\{1,\ldots,n\}\) index the voters, let \(\Metrics=\{f_1,\ldots,f_k\}\) be the metrics, and let \(\Projects=\{p_1,\ldots,p_m\}\) be the projects. A rational matrix \(\val\in[0,1]^{\Projects\times\Metrics}\) is public and fixed, where \(\val[p,f]\) is project \(p\)'s value on metric \(f\). Voter \(i\in\Voters\) reports \(\imp_i\in[0,1]^{\Metrics}\). The admissible report domain is one of the following:
\begin{itemize}
\item \emph{fractional}: \(\imp_i(f)\in[0,1]\);
\item \emph{cumulative}: \(\imp_i(f)\ge0\) and \(\sum_{f\in\Metrics}\imp_i(f)=1\);
\item \emph{approval}: \(\imp_i(f)\in\{0,1\}\);
\item \emph{plurality}: exactly one coordinate of \(\imp_i\) is 1 and all others are zero.
\end{itemize}
For each metric \(f\), the \emph{mean rule} sets
\[
 w_f=\frac1n\sum_{i\in\Voters}\imp_i(f).
\]
The \emph{median rule} sets \(w_f\) to the median of the \(n\) reports on \(f\). For even \(n\), this is the arithmetic mean of the two middle order statistics. The resulting project-score vector \(\score\in\mathbb{R}^{\Projects}\) is
\begin{equation}\label{eq:score}
\score(p)=\sum_{f\in\Metrics}w_f\val[p,f]\qquad(p\in\Projects).
\end{equation}
We write \(\score'\) for the project-score vector after an intervention.
\begin{remark}[Order of median and scoring]\label{rem:median-order}
Under the mean, aggregating weights and then scoring equals scoring each ballot and then averaging, by linearity of~\eqref{eq:score}. Under the median the two orders differ. Retro Funding~4 took, for each project, the median of the allocations induced by the individual ballots and then rescaled the result to the round size~\cite{optimism2024manual}; rescaling is needed because per-project medians of budget-balanced allocations are not budget-balanced (three ballots $(1,1,0)$, $(1,0,1)$, $(0,1,1)$ have per-project medians $(1,1,1)$). We study the coordinate-wise median of the weights, whose scores are not renormalized. With one voter, taking medians before or after scoring gives the same unnormalized scores.
\end{remark}
Value-blindness concerns only the aggregation of reported importance weights into \(w\); the final project scores still depend on the public value matrix through \(\score=\val w\).
\paragraph{Example}
Consider two projects and three metrics with
\[
\val=\begin{pmatrix}1&0.2&0.6\\0.3&0.9&0.5\end{pmatrix},
\]
and three cumulative reports
\[
(0.6,0.4,0),\qquad(0.2,0.3,0.5),\qquad(0.5,0,0.5).
\]
The mean aggregate and resulting score are
\[
(13/30,7/30,1/3)\quad\text{and}\quad\score\approx(0.680,0.507),
\]
respectively. The coordinate-wise median is \((0.5,0.3,0.5)\), yielding \(\score=(0.86,0.67)\). Coordinate-wise median aggregation need not preserve the cumulative normalization of the individual reports. Our scoring rule permits this: the cumulative constraint applies to individual reports, not to the aggregate.
\section{Exact Score Reachability}
All numerical inputs are rational and binary encoded. Each decision problem includes a target \(\target\in\mathbb{Q}^{\Projects}\) and asks whether an allowed intervention can produce \(\score'=\target\). Budgets are nonnegative integers for MS, MR, approval PM, and plurality PM, and nonnegative rationals for fractional or cumulative PM. The four interventions are as follows.
\paragraph{Report choice (RC)}
Only one ballot can change; the metrics and aggregation rule are fixed.
All reports except that of a designated voter \(i^\star\) are fixed. The question is whether some admissible \(\imp_{i^\star}\) reaches~\(\target\).
\paragraph{Metric selection (MS)}
The omitted metrics are removed from the value matrix, and the ballots are restricted to the retained metrics.
Choose a retained set \(S\subseteq\Metrics\) with \(|S|\le B\), requiring \(S\ne\emptyset\) for cumulative reports. For fractional and approval reports, coordinates outside \(S\) are deleted, and retained coordinates are not renormalized. For a cumulative report with positive retained mass, the new weight of \(f\in S\) is
\[
\imp_i^S(f)=\frac{\imp_i(f)}{\sum_{g\in S}\imp_i(g)}.
\]
For example, retained weights \(0.2,0.3\) become \(0.4,0.6\).
Each instance fixes an order on the metrics; if the denominator is zero, all mass is assigned to the first metric in the nonempty set \(S\). This is a technical, non-neutral completion of the rule that makes the intervention defined for every cumulative profile; none of our hardness proofs relies on this convention. A plurality vote on an omitted metric is dropped: it contributes zero on every retained coordinate, while the mean and median still aggregate \(n\) voter reports. The budget bounds the number of retained metrics, as in shortlist selection.
\paragraph{Metric replication (MR)}
We add copies while keeping all the original metrics.
Choose clone counts \(t_f\in\mathbb{Z}_{\ge0}\) satisfying \(\sum_f t_f\le B\). The \emph{clone group} \(C(f)\) consists of the original metric \(f\) and its \(t_f\) added copies; all have the same project-value column. Under fractional and approval elicitation, every clone copies \(f\)'s report coordinate. Under cumulative elicitation, each voter's original weight on \(f\) is instead redistributed across \(C(f)\), subject to
\[
\sum_{g\in C(f)}\imp'_i(g)=\imp_i(f).
\]
For example, weight \(0.6\) may be split into \(0.2\) on the original and \(0.4\) on its copy.
Under plurality elicitation, a vote for \(f\) may move to any metric in \(C(f)\), but not to another clone group. Thus cloning may redistribute, but cannot create, cumulative weight or plurality support for an original metric. Fractional and approval reports are copied because those domains impose no across-coordinate normalization. The clone counts and permitted induced reports are part of the intervention.

Redistribution belongs to the replication intervention, without assuming that a particular actor controls the split. MR asks whether any admissible redistribution reaches the target. Conservation ensures that additional representations do not create additional importance or plurality support. Under the mean any admissible split preserves scores in these two domains; under the median it need not.
\paragraph{Budgeted profile modification (PM)}
Unlike RC, several ballots may change, with total cost at most \(B\).
Replace the report profile by another admissible profile subject to a budget. For fractional and cumulative reports the cost is \(\sum_{i,f}|\imp'_i(f)-\imp_i(f)|\). For approval reports it is the number of entries that change, and for plurality reports it is the number of voters whose selected metric changes.

\section{Limitations of Value-Blind Aggregation}\label{sec:axioms}
Before classifying the two rules, we ask whether a value-blind coordinate-wise rule can meet two natural benchmarks. The following results rule out universal guarantees within the stated classes. Throughout, a rule maps a fractional report profile to an aggregate \(w\in[0,1]^{\Metrics}\).

A rule is \emph{value-blind} if its aggregate weights do not depend on \(\val\); \emph{metric-wise separable} if each \(w_f\) depends only on reports about \(f\); \emph{metric-neutral} if the same coordinate function is used for every metric; \emph{anonymous} if voters are interchangeable; and \emph{unanimous} if identical reports \(a\) on a coordinate yield aggregate \(a\). Metric neutrality is stated explicitly because separability alone permits a different function for each named metric.

For voter \(i\), let \(\score_i(p)=\sum_f\imp_i(f)\val[p,f]\) be the score vector induced by the voter's truthful weights. The voter's loss is \(\|\score-\score_i\|_1\). A rule is strategyproof for this loss if no unilateral misreport reduces it. It is \emph{score-distance welfare minimizing} if it minimizes \(\sum_i\|\score-\score_i\|_1\) over all aggregate weights in \([0,1]^{\Metrics}\).
\begin{theorem}\label{thm:welfare}
With three voters, three metrics, and three projects, no value-blind rule on the fractional report domain is score-distance welfare minimizing for every value matrix.
\end{theorem}
\begin{proof}
Fix truthful reports $e_1,e_2,e_3$. For $\val=I_3$, welfare loss is $\sum_i\|w-e_i\|_1$. Each coordinate has two ideal zeros and one ideal 1, so the unique coordinate-wise minimizer is zero. Thus any universally welfare-minimizing rule must return $w=0$ on this profile.

Now let all three value rows equal $(1,2/3,1/3)$. Value-blindness forces the same output. Its total loss is
\[
3(1+2/3+1/3)=6.
\]
But the feasible aggregate $w=e_2$ gives every project score $2/3$ and total loss
\[
3\bigl(|1-2/3|+0+|1/3-2/3|\bigr)=2.
\]
Hence the forced output is not welfare minimizing.
\end{proof}
\begin{theorem}\label{thm:sp}
For three voters and at least two metrics, no rule on the fractional report domain is simultaneously value-blind, metric-wise separable, metric-neutral, anonymous, unanimous, and strategyproof.
\end{theorem}
\begin{proof}
Use two metrics and one project. The axioms imply a common symmetric coordinate function $g:[0,1]^3\to[0,1]$, with $g(0,0,0)=0$ and $g(1,1,1)=1$. Set $a=g(1,0,0)$ and $b=g(1,1,0)$.

If $a+b\ne1$, take reports $(1,0),(0,1),(0,1)$ and value row $(1,1)$. The aggregate score is $a+b$, whereas voter 1's ideal is 1. Reporting $(0,1)$ makes both coordinates unanimous and reaches score 1, a strict improvement.

Suppose $a+b=1$. Take reports $(1,0),(0,1),(1,1)$ and value row $(1,b)$. Both aggregate coordinates equal $b$, giving score $b+b^2$. If $b+b^2\ne1$, voter 1 improves strictly by reporting $(0,1)$: the aggregate becomes $(a,1)$ and its score is $a+b=1$, their ideal.

If $b+b^2=1$, then $b>1/2$ and $a<b$. Voter 2's ideal is $b$ and their loss is $b^2$. Reporting $(0,0)$ changes the aggregate to $(b,a)$, giving loss $ab<b^2$.

When $b$ is irrational, replace the second value coefficient by a sufficiently close rational number. For the chosen deviation, the strict improvement persists because both losses are continuous functions of this coefficient; the report profile and aggregate weights remain fixed by value-blindness. Additional zero-valued metrics extend the construction to any larger metric set.
\end{proof}
The welfare result requires only value-blindness, while the strategyproofness result also requires separability, metric neutrality, anonymity, and unanimity. The mean and the median satisfy all of these axioms, so by \cref{thm:sp} neither is strategyproof for the score-distance loss with three voters. The remainder compares what mean and median allow an intervention to reach.

\section{Complexity Landscape}\label{sec:landscape}
\Cref{tab:landscape} summarizes the complete classification. A ``P'' entry denotes a polynomial-time algorithm. ``Invariant'' means that the replication operation cannot change \emph{any} score vector, which is stronger than polynomial-time solvability. ``NP-hard'' denotes worst-case hardness.

Three patterns are visible. First, under the mean, report choice and profile modification on the fractional and cumulative domains are linear programs, and replication on the cumulative and plurality domains cannot change any score. Second, every hardness entry shared by the two aggregators is proved with a single voter, for whom mean and median coincide, so those cells reflect combinatorial structure in the value matrix rather than either aggregator. Third, the median sharply separates the report domains: fractional RC and PM are polynomial via interval and convex-cost formulations; all four plurality interventions are polynomial because the aggregate has sparse support; but all four cumulative interventions are NP-hard. In the cumulative domain, the simplex constraint and clone-group redistribution can themselves enforce discrete choices.
\begin{table}[t]
\caption{Exact score reachability. RC: report choice; MS: metric selection; MR: metric replication; PM: budgeted profile modification.}
\label{tab:landscape}\centering
\begin{tabular}{@{}llcc@{}}
\toprule
Report domain & Intervention & Mean & Median \\
\midrule
\multirow{4}{*}{Fractional} & RC & P & P \\
 & MS & NP-hard & NP-hard \\
 & MR & NP-hard & NP-hard \\
 & PM & P & P \\
\midrule
\multirow{4}{*}{Cumulative} & RC & P & NP-hard \\
 & MS & NP-hard & NP-hard \\
 & MR & \textbf{Invariant} & NP-hard \\
 & PM & P & NP-hard \\
\midrule
\multirow{4}{*}{Approval} & RC & NP-hard & NP-hard \\
 & MS & NP-hard & NP-hard \\
 & MR & NP-hard & NP-hard \\
 & PM & NP-hard & NP-hard \\
\midrule
\multirow{4}{*}{Plurality} & RC & P & P \\
 & MS & NP-hard & P \\
 & MR & \textbf{Invariant} & P \\
 & PM & NP-hard & P \\
\bottomrule
\end{tabular}
\end{table}
The main text gives full proofs for the shared binary-value reductions, cumulative metric selection, the fractional-median algorithms, sparse median support, and mean replication invariance. All remaining proofs are provided below and in \cref{app:proof-index,app:polynomial,app:hardness}; the proof index covers all 32 cases.
\paragraph{Routine cases.}
Under the mean, fractional and cumulative RC and PM are polynomial-time solvable by linear programming, and plurality RC is solved by enumerating the designated voter's report. The hardness results for fractional MS/MR and approval RC/MS/MR/PM hold already with one voter and therefore transfer to the median. They use binary value matrices and reductions from \textsc{Exact Cover by 3-Sets}; the hardness is consequently caused by the combinatorial choice of metrics rather than by large numerical values. Plurality--mean MS and PM are also NP-hard. Proofs of the routine algorithms and plurality--mean PM appear in \cref{app:polynomial,app:hardness}.
\begin{theorem}[X3C-based hardness]\label{thm:x3c-hardness}
Fractional MS and MR and approval RC, MS, MR, and PM are NP-hard under both mean and median aggregation, even with one voter and binary project values. Plurality--mean MS is NP-hard with binary project values.
\end{theorem}
\begin{proof}
Let \((X,\mathcal C)\) be an instance of \textsc{Exact Cover by 3-Sets}, where \(|X|=3q\).  Create one project for each element, one metric for each triple, and use the element--triple incidence matrix as \(\val\).  Several variants of this common construction give the claimed results.

For fractional or approval MS, use one voter who reports 1 on every metric, set the retention budget to \(q\), and target score 1 on every project.  For approval RC, let the single voter choose the approved metrics and use the same target.  For approval PM, start from the all-zero report and give a modification budget of \(q\).  In each case, the target requires every element to be covered exactly once, and summing the project scores forces exactly \(q\) selected triples.

For fractional or approval MR, let the single voter report 1 on every original metric.  Set the target to the original score plus the all-ones vector and give a clone budget of \(q\).  Each clone adds the incidence column of its parent metric, so the added clones reach the target exactly if and only if their parent triples form an exact cover.  Repeating a triple would give increment 2 on its three elements and cannot occur in a feasible solution.  Because all these constructions have one voter, mean and median coincide.

For plurality--mean MS, create one voter per triple, voting for that triple's metric.  If there are \(n=|\mathcal C|\) voters, retaining a triple metric contributes its incidence column divided by \(n\), whereas a vote for an omitted metric contributes zero.  With budget \(q\) and target \(1/n\) on every project, the retained metrics must form an exact cover.  All values in these constructions are binary.
\end{proof}
\begin{theorem}
\label{thm:cumulative-ms}
Metric selection is NP-hard for cumulative reports under mean and median aggregation, even with one voter.
\end{theorem}

\begin{proof}
Reduce from \textsc{Exact Cover by 3-Sets}~\cite{garey1979computers}.  Let \(X\) contain \(3q\) elements and let \(\mathcal{C}\) be a collection of 3-subsets.  Create one project per element and one metric per set, with binary incidence values.  A single cumulative voter initially distributes weight uniformly over all metrics.  Set the retention budget to \(q\) and every target project score to \(1/q\).

If an exact cover exists, retain its \(q\) metrics.  Renormalization makes every retained weight \(1/q\), and every element project receives score \(1/q\).  Conversely, suppose a retained set of size \(r\le q\) reaches the target.  Renormalization gives each retained metric weight \(1/r\).  If element \(x\) occurs in \(d_x\) retained sets, then
\[
 \frac{d_x}{r}=\frac1q.
\]
The target is positive, so \(d_x\ge1\) and hence \(r\ge q\).  Therefore \(r=q\) and every \(d_x=1\), which is an exact cover.  One voter makes mean and median identical.
\end{proof}
The median yields more distinctive structure. We first record the one-coordinate fact behind the fractional algorithms.
\begin{lemma}[Achievable median interval]\label{lem:median-interval}
Fix one metric and the reports of the other \(n-1\) voters. The median values achievable by changing the designated voter's coordinate form a closed interval computable in polynomial time.
\end{lemma}
\begin{proof}
Let the other reports be \(a_1\le\cdots\le a_{n-1}\), and let the designated coordinate be \(x\in[0,1]\).

If \(n=1\), the interval is \([0,1]\).  If \(n=2q+1\ge3\), the median of the multiset \(\{a_1,\ldots,a_{2q},x\}\) is
\[
 \min\{a_{q+1},\max\{a_q,x\}\},
\]
so the achievable interval is \([a_q,a_{q+1}]\).

If \(n=2\), the median is \((a_1+x)/2\), giving interval \([a_1/2,(a_1+1)/2]\).  Finally, if \(n=2q\ge4\), the median is the mean of the two middle order statistics.  As \(x\) increases, this value changes continuously and monotonically from \((a_{q-1}+a_q)/2\) to \((a_q+a_{q+1})/2\).  Hence every value in that interval, and no value outside it, is achievable.
\end{proof}
\begin{theorem}[Fractional reports under the median]\label{thm:fractional-median}
Under median aggregation, fractional RC and fractional PM are solvable in polynomial time.
\end{theorem}
\begin{proof}
\emph{Report choice.}
For each metric $f$, compute its attainable interval $I_f$ using \cref{lem:median-interval}. Introduce $w_f\in I_f$ and impose
\[
\sum_f w_f\val[p,f]=\target(p)\qquad(p\in\Projects).
\]
This is a polynomial-size rational LP. Every admissible report yields a feasible aggregate. Conversely, fractional coordinates are independent, so each feasible $w_f$ can be realized separately and the corresponding report coordinates combined.

\emph{Profile modification.}
Fix a metric and sort its original reports as $a^f_1\le\cdots\le a^f_n$. For any modified multiset, matching its sorted entries to these sorted original entries minimizes $L_1$ cost: an inverted pair can be exchanged without increasing cost, since for $a_i\le a_j$ and $b_i>b_j$,
\[
|a_i-b_j|+|a_j-b_i|\le|a_i-b_i|+|a_j-b_j|.
\]
Thus we may optimize over sorted modified columns. Write $(z)_+=\max\{z,0\}$.

For odd $n=2q+1$, forcing median $w_f$ sets the middle entry to $w_f$, bounds the lower entries above by $w_f$, and bounds the upper entries below by $w_f$. Projecting each original entry onto its permitted interval preserves sorted order and attains the minimum cost
\[
\begin{aligned}
c_f(w_f)={}&\sum_{j=1}^{q}(a^f_j-w_f)_+
+|a^f_{q+1}-w_f|\\
&+\sum_{j=q+2}^{2q+1}(w_f-a^f_j)_+.
\end{aligned}
\]
For even $n=2q$, let $\ell_f\le u_f$ be the modified middle entries, with $0\le\ell_f\le u_f\le1$. The same projection argument gives
\[
\begin{aligned}
c_f(\ell_f,u_f)={}&\sum_{j=1}^{q-1}(a^f_j-\ell_f)_+
+|a^f_q-\ell_f|\\
&+|a^f_{q+1}-u_f|
+\sum_{j=q+2}^{2q}(u_f-a^f_j)_+.
\end{aligned}
\]
The median is then $w_f=(\ell_f+u_f)/2$. Empty sums cover $n=1$ and $n=2$.

In the odd case impose $0\le w_f\le1$. In either parity, use nonnegative epigraph variables to linearize the positive-part and absolute-value terms, impose the score equations above, and bound the sum of costs by $B$. These costs are convex and piecewise linear in the displayed variables. Because fractional reports impose no cross-metric constraint, the minimum column costs add, and their attaining modifications can be combined into an admissible profile. The resulting polynomial-size LP is therefore feasible exactly when the target is reachable within budget.
\end{proof}

\paragraph{Cumulative reports under the median.}
The cumulative domain behaves differently because every report lies on the simplex. This coupling is strong enough to force discrete choices even though the coordinates themselves are continuous.
\begin{theorem}\label{thm:cumulative-median}
Under median aggregation, cumulative RC, PM, and MR are NP-hard. All three results hold with three voters; the MR and PM reductions use binary project values. Together with NP-hardness of cumulative MS, the entire cumulative--median row is hard. The RC and PM reductions below are from \textsc{Subset Sum} and \textsc{Partition}, respectively.
\end{theorem}
\begin{proof}
\emph{Report choice.}
We reduce from \textsc{Subset Sum}.  Let $a_1,\ldots,a_r$ be positive integers and let $A$ be the target; instances with $A>\sum_i a_i$ are trivially negative, so assume $0<A\le\sum_i a_i$.  Set
\[
H=\sum_{i=1}^r a_i,
\qquad
U=\frac{1}{4r},
\qquad
L=\frac{1}{12r}.
\]
Thus $U=3L$.

For every item $i$, create two metrics $f_i^0,f_i^1$, and create one anchor metric $z$.  There are three voters; voter 1 is the designated voter whose cumulative report may be changed.  The two fixed voters report, on every item metric,
\[
\imp_2(f_i^0)=\imp_2(f_i^1)=U,
\qquad
\imp_3(f_i^0)=\imp_3(f_i^1)=L.
\]
On the anchor metric let
\[
\imp_2(z)=\frac12,
\qquad
\imp_3(z)=\frac56.
\]
Both fixed reports are cumulative because $2rU+1/2=1$ and $2rL+5/6=1$.

With three voters, if voter 1 reports $x_f$ on an item metric, its median is
\[
w_f=\min\{U,\max\{L,x_f\}\}.
\]
Similarly,
\[
w_z=\min\left\{\frac56,
                \max\left\{\frac12,x_z\right\}\right\}.
\]
Create an anchor project whose only nonzero value is 1 on $z$, and set its target to $3/4$.  Since $3/4$ lies strictly between the two fixed anchor reports, target reachability forces $x_z=3/4$.  Voter 1 therefore has exactly $1/4=rU$ total mass available for the $2r$ item metrics.

For every item $i$, create a project with value 1 on $f_i^0$ and $f_i^1$ and zero elsewhere, and set its target to $L+U$.  Hence
\[
w_i^0+w_i^1=L+U.
\]
We claim that realizing this equality requires
\[
x_i^0+x_i^1\ge U,
\]
with equality only for the two configurations
\[
(x_i^0,x_i^1)=(0,U)\quad\text{or}\quad(U,0),
\]
which induce medians $(L,U)$ and $(U,L)$, respectively.  If both medians are strictly between $L$ and $U$, the clamp is the identity and the pair uses strategic mass $L+U>U$.  Otherwise the equality $w_i^0+w_i^1=L+U$ forces the two medians to be the opposite endpoints $L$ and $U$; producing the upper endpoint requires the corresponding strategic coordinate to be at least $U$, so the pair again uses at least $U$, with equality precisely at the stated reports.

There are $r$ pairs and voter 1 has exactly $rU$ mass available for them.  Hence every pair must attain its lower bound $U$, and each item induces a binary choice between $(L,U)$ and $(U,L)$.

Finally create one project $p^\star$ with
\[
\val[p^\star,f_i^1]=\frac{a_i}{H},
\qquad
\val[p^\star,f_i^0]=\val[p^\star,z]=0,
\]
and target
\[
\target(p^\star)=
\frac{L}{H}\sum_{i=1}^r a_i
+\frac{U-L}{H}A.
\]
If $S=\{i:w_i^1=U\}$, then
\[
\score(p^\star)=
\frac{L}{H}\sum_{i=1}^r a_i
+\frac{U-L}{H}\sum_{i\in S}a_i.
\]
Thus the final target is reached exactly when $\sum_{i\in S}a_i=A$.  Conversely, any subset summing to $A$ defines a valid cumulative report by choosing $(0,U)$ on its item pairs, $(U,0)$ on the others, and $x_z=3/4$.  All values lie in $[0,1]$ and all rational numbers have polynomial encoding length.

\emph{Metric replication.}
Reduce from \textsc{Exact Cover by 3-Sets}~\cite{garey1979computers}.  Let $X$ contain $3q$ elements and let $\mathcal C=\{C_1,\ldots,C_r\}$ be a collection of triples.  Set $c=1/(2r)$.  Create one project $p_x$ for every $x\in X$, one metric $f_C$ for every $C\in\mathcal C$, and one dummy metric $d$.  Let
\[
\val[p_x,f_C]=1\quad\text{iff }x\in C,
\qquad
\val[p_x,d]=0.
\]
There are three voters.  On every set metric $f_C$ their reports are
\[
(2c,c,c),
\]
and on $d$ they are $(0,1/2,1/2)$.  These reports are cumulative: voter 1 has total mass $r(2c)=1$, while voters 2 and 3 each have mass $rc+1/2=1$.

Initially every set metric has median $c$.  Let $s_0(p_x)=c\,|\{C\in\mathcal C:x\in C\}|$.  Set clone budget $B=q$ and target
\[
\target(p_x)=s_0(p_x)+c
\qquad(x\in X).
\]

Consider a clone group of a set metric.  If the three voters place masses $y_{1g},y_{2g},y_{3g}$ on clone coordinate $g$, then for nonnegative numbers
\[
\operatorname{med}(y_{1g},y_{2g},y_{3g})
\le \frac{y_{1g}+y_{2g}+y_{3g}}{2}.
\]
Therefore, if $M_C$ is the sum of the median weights across the entire clone group,
\[
M_C\le
\frac12\sum_g(y_{1g}+y_{2g}+y_{3g})
=\frac12(2c+c+c)=2c.
\]
Without replication $M_C=c$, so a set metric can increase its total median contribution by at most $c$, regardless of the number of clones.  One clone attains the upper bound: redistribute the three voters' masses over the original and clone as
\[
(c,c),\qquad(c,0),\qquad(0,c),
\]
so both coordinates have median $c$ and $M_C=2c$.

If an exact cover exists, add one clone to each of its $q$ set metrics and use this redistribution.  Every element project then increases by exactly $c$.

Conversely, suppose at most $q$ clones reach the target.  For each set metric let $\Delta_C=M_C-c$.  An uncloned metric has $\Delta_C=0$, while every cloned group has $\Delta_C\le c$.  The target equations give
\[
\sum_{C\ni x}\Delta_C=c
\qquad(x\in X).
\]
Summing over all $3q$ elements and using that every set has three elements yields
\[
\sum_C\Delta_C=qc.
\]
Let $A$ be the set of set metrics receiving at least one clone.  Then
\[
qc=\sum_C\Delta_C\le |A|c\le Bc\le qc.
\]
Thus every inequality is tight: $|A|=q$ and $\Delta_C=c$ for each $C\in A$.  Hence no clone is wasted on the dummy metric or as an additional clone of an already active set metric.  For every element $x$ the target equation becomes
\[
c\,|\{C\in A:x\in C\}|=c,
\]
so every element belongs to exactly one set in $A$.  Thus $A$ is an exact cover.

\emph{Profile modification.}
We reduce from \textsc{Partition}~\cite{garey1979computers}.  If the total sum of the source integers is odd, map the instance to any fixed negative instance.  Otherwise write the positive integers as $a_1,\ldots,a_r$ with
\[
\sum_{i=1}^r a_i=2A,
\]
and ask whether some subset sums to $A$.  Define
\[
t_i=\frac{a_i}{4A},
\qquad
T=\frac14,
\qquad
F=\frac34.
\]
Then $\sum_i t_i=1/2$.  Also $a_i\le2A$, so $0<t_i\le1/2$ and $2t_i\le1$.

Create one item metric $f_i$ for every item, two reservoir metrics $r_1,r_2$, and one guard metric $g$.  There are three voters.  Their initial nonzero reports are
\[
\begin{aligned}
\imp_1(r_1)&=T, &\imp_1(g)&=F,\\
\imp_2(r_2)&=T, &\imp_2(g)&=F,\\
\imp_3(f_i)&=2t_i &&\text{for every }i.
\end{aligned}
\]
All unspecified entries are zero.  Each report is cumulative: voters 1 and 2 have total mass $T+F=1$, while voter 3 has total mass $\sum_i2t_i=1$.

For each item $i$, create a project $p_i$ whose only nonzero value is 1 on $f_i$, and set $\target(p_i)=t_i$.  Create a guard project whose only nonzero value is 1 on $g$, with target $F$.  The reservoir metrics have value zero on every project.  Set the modification budget to $B=1$.

Let $\imp'$ be any target-reaching profile and let
\[
P=\sum_{j,f}\max\{\imp'_j(f)-\imp_j(f),0\}
\]
be its total positive change.  Since every old and new report is cumulative, for each voter total positive change equals total negative change.  Hence the total $L_1$ modification cost equals $2P$, and the budget implies $P\le1/2$.

For item $i$, the initial column is $(0,0,2t_i)$.  To have new median $t_i$, at least two entries must be at least $t_i$.  Thus at least one of voters 1 and 2 must increase from zero to at least $t_i$.  Summing over the items gives
\[
P\ge\sum_i t_i=\frac12.
\]
Consequently $P=1/2$.  Since the item coordinates of voters 1 and 2 alone already require positive change $1/2$, every item contributes exactly $t_i$ positive change and there is no positive change on any other coordinate.  For each item, exactly one of voters 1 and 2 therefore increases its report from 0 to exactly $t_i$, while the other remains at 0.

Voter 3 cannot decrease any coordinate: because their report must continue to sum to one, any decrease would require a positive change elsewhere, but no positive-change budget remains.  Hence voter 3 is unchanged.  On the guard metric the resulting third entry is still zero.  If either voter 1 or voter 2 decreased its guard entry below $F$, the guard median would fall below its target $F$.  Thus both guard entries remain exactly $F$.

The item increases of voters 1 and 2 can therefore be balanced only by decreasing their respective reservoir coordinates.  Let
\[
S=\{i:\imp'_1(f_i)=t_i\}.
\]
Cumulativity of voters 1 and 2 gives
\[
\sum_{i\in S}t_i\le T,
\qquad
\sum_{i\notin S}t_i\le T.
\]
The two left-hand sides sum to $1/2=2T$, so both inequalities are equalities.  In particular,
\[
\sum_{i\in S}t_i=T=\frac14,
\]
which is equivalent to $\sum_{i\in S}a_i=A$.  Thus a target-reaching modification yields a partition.

Conversely, if $S$ is a partition solution, increase voter 1's item coordinate to $t_i$ for every $i\in S$, increase voter 2's coordinate to $t_i$ for every $i\notin S$, and decrease both reservoir coordinates from $T$ to zero.  Both reports remain cumulative.  Every item column is either $(t_i,0,2t_i)$ or $(0,t_i,2t_i)$ and therefore has median $t_i$, while the guard median remains $F$.  Total positive change is $1/2$, total negative change is $1/2$, and the modification cost is exactly $B=1$.  Hence the target is reachable.
\end{proof}
The plurality--median column is polynomial for a different structural reason. Let \(c_f\) be the number of voters selecting metric \(f\).
\begin{lemma}[Sparse median support]\label{lem:sparse-median}
If \(n=2q+1\), coordinate \(f\)'s median is 1 exactly when \(c_f\ge q+1\), and at most one coordinate is nonzero. If \(n=2q\), its median is 1 when \(c_f\ge q+1\), is \(1/2\) when \(c_f=q\), and is zero otherwise. There is at most one coordinate of value 1 and at most two of value \(1/2\).
\end{lemma}
\begin{proof}
Each coordinate contains only \(c_f\) ones and \(n-c_f\) zeros, so the claim follows directly from the middle order statistic(s) and \(\sum_f c_f=n\).
\end{proof}
\begin{theorem}\label{thm:plurality-median}
All four exact-reachability interventions are polynomial-time solvable for plurality reports under median aggregation.
\end{theorem}
\begin{proof}
For report choice, enumerate the designated voter's \(k\) reports.

For metric selection under the dropped-vote semantics, retaining a metric preserves its original count and omitting it sets its coordinate count to zero.  By \cref{lem:sparse-median}, only metrics with count at least \(q+1\) for odd \(n\), or at least \(q\) for even \(n\), can affect the score; there are at most two such metrics.  Enumerate which of these metrics are retained and compare the resulting score with \(\target\).  Inactive retained metrics are unnecessary, so the retention budget is checked directly.

For profile modification, enumerate the median-support patterns allowed by the parity of \(n\): no support; one coordinate of value 1; one coordinate of value \(1/2\); or two coordinates of value \(1/2\).  There are \(O(k^2)\) patterns.  For odd \(n=2q+1\), a supported coordinate requires at least \(q+1\) votes and every zero coordinate at most \(q\). For even \(n=2q\), a value-1 coordinate requires at least \(q+1\), a value-\(1/2\) coordinate exactly \(q\), and every zero coordinate at most \(q-1\). Build a transportation network with supply \(c_f\) at each original metric and one destination per final metric.  Keeping a vote at its original metric costs zero and moving it costs one; the destination bounds encode the chosen support pattern.  A minimum-cost flow of value \(n\) therefore gives exactly the minimum number of changed voters.  For each pattern, compute its score vector and accept exactly when it equals \(\target\) and the minimum flow cost is at most \(B\).

For metric replication, the total vote count associated with each original metric is fixed, while that count may be partitioned among the original and its clones.  Enumerate the possible nonzero support pattern by clone group, allowing two half-valued coordinates from the same group.  There are \(O(k^2)\) such patterns.  For odd \(n=2q+1\ge3\), a clone group designated to supply the value-1 coordinate is feasible if \(c_f\ge q+1\), in which case all its votes can remain on that coordinate.  Every other clone group needs $\max\{1,\lceil c_f/q\rceil\}$ zero-median coordinates: each may contain at most $q$ votes, and the original coordinate remains even when $c_f=0$.

For even \(n=2q\ge4\), a clone group designated to supply a value-1 coordinate is feasible if \(c_f\ge q+1\), and that coordinate can absorb all its votes.  Otherwise, suppose a clone group supplies \(h\in\{0,1,2\}\) half-valued coordinates.  Feasibility requires \(c_f\ge hq\); those coordinates use \(hq\) votes, and the remainder must be split among zero-median coordinates containing at most \(q-1\) votes each.  The clone group therefore needs
\[
 \max\left\{1,\;h+\left\lceil\frac{c_f-hq}{q-1}\right\rceil\right\}
\]
coordinates.  For each pattern, subtract the one original coordinate in every clone group and sum the remainder to obtain the minimum number of added clones.  The pattern's score is the sum of the original value columns weighted by their supported clone coordinates. Compare this score with \(\target\) and the minimum clone count with \(B\). All counts are at most \(n\), so the calculation is polynomial.

It remains to handle the constant-size electorates excluded from the formulas.  For \(n=1\), RC and PM enumerate the single voter's possible selected metric, checking the changed-voter budget for PM. MS can only retain the originally selected metric or omit it, yielding its value column or the zero score vector, subject to the retention budget. MR cannot change the score because that vote may move only within its clone group and every clone has the same value column.  For \(n=2\), the coordinate-wise median equals the mean.  RC is enumerated, MS need inspect only the two originally selected metrics, PM enumerates the \(k^2\) final profiles, and MR is invariant under within-group movement.  Hence all four interventions are polynomial also for \(n\le2\).
\end{proof}
\paragraph{Replication invariance under the mean.}
A final structural contrast is that clone-consistent replication cannot change mean scores in the normalized domains.
\begin{theorem}\label{thm:mean-clone-invariance}
Under mean aggregation, metric replication preserves every project score for cumulative and plurality reports.
\end{theorem}
\begin{proof}
For cumulative reports, each voter preserves their mass in every clone group $C(f)$. Hence its total mean weight is
\[
 \sum_{g\in C(f)}\frac1n\sum_i\imp'_i(g)
 =\frac1n\sum_i\imp_i(f).
\]
All columns in $C(f)$ equal the original value column, so its contribution to every project is unchanged. Summing over clone groups proves invariance.

For plurality reports, each voter contributes $1/n$ times the value column of their selected metric. Moving that vote within its clone group replaces the column by an identical copy and leaves the contribution unchanged. Summing over voters proves invariance.
\end{proof}
This invariance is specific to the mean: splitting cumulative reports across clones can change coordinate-wise medians, and cumulative-median MR is NP-hard by \cref{thm:cumulative-median}.

\section{Manipulation-Gain Experiments}\label{sec:experiment}
The complexity table asks whether a prescribed score can be reached. It does not say how often a voter can benefit by misreporting or how large the gain can be. We study these questions for RC in a controlled synthetic experiment, varying the electorate size, report domain, and aggregation rule, and in an experiment on the public Retro Funding~4 ballots. We focus on RC because it is the intervention of a single voter, who has a direct individual objective. The code, data, and results for both experiments are available on \href{https://github.com/EyalBriman/strategic-interventions-metric-voting}{GitHub}.
\paragraph{Outcome and objective}
For a designated voter \(i\), let \(\score_i=\val\imp_i\) be the project-score vector induced by that voter's truthful report. Let \(\score^0\) be the collective score under truthful reporting and let \(\score^r\) be the collective score when only \(i\)'s report is replaced by \(r\). We measure the best normalized reduction in score-distance,
\begin{equation}\label{eq:gain}
G_i=\frac{\|\score^0-\score_i\|_1-\min_r\|\score^r-\score_i\|_1}{\|\score^0-\score_i\|_1}.
\end{equation}
The minimum ranges over the relevant report domain and includes the truthful report. Hence \(G_i\in[0,1]\): zero means that no admissible deviation improves this loss, and one means that the voter's ideal score vector is reached. We set \(G_i=0\) when the denominator is zero. The loss is the one from \cref{sec:axioms}.
As in budget aggregation~\cite{freeman2021truthful} and spatial models of voting~\cite{bulteau2021aggregation}, we measure how far the outcome is from the voter's ideal, here on project scores rather than weights. We interpret the truthful weights as voter \(i\)'s evaluation of the metrics, so \(\score_i\) is that voter's evaluation of the projects. We report whether a beneficial deviation exists, the best normalized gain, and whether the ideal vector is reached exactly.
\subsection{Experimental Design}\label{sec:experimental-design}
Following experimental guidance for computational social choice~\cite{boehmer2024guide}, the balanced design uses \(n\in\{5,11,21\}\), \(k\in\{3,5,8\}\), \(m\in\{5,10\}\), two Dirichlet concentrations, two value generators, and 40 repetitions per cell. It contains 2,880 instances and 23,040 domain--aggregator evaluations; each plotted point pools 960 evaluations. Odd \(n\) isolates electorate-size dilution from the even-median convention.

Latent weights follow symmetric Dirichlet distributions with \(\alpha\in\{0.5,2\}\). Cumulative reports retain the simplex vector; fractional reports divide it by its largest coordinate; approval selects coordinates at least as large as its median; and plurality selects a largest coordinate. This paired mapping gives all four domains a common latent basis. Project values are either independent \(\mathrm{Beta}(2,2)\) draws or correlated within three clusters through shared \(\mathrm{Beta}(2,2)\) factors plus Gaussian noise of standard deviation \(0.08\), clipped to \([0,1]\). We use seed 20270826 and 1,000 stratified percentile-bootstrap resamples. Full construction details appear in \cref{app:reproducibility}.

Seven domain--aggregator pairs use exact best responses, up to numerical solver tolerance: linear programs handle fractional reports under both aggregators and cumulative reports under the mean, while approval and plurality reports are enumerated. For cumulative-median we use 1,024 reproducible candidate cumulative reports, so the reported gain is a lower bound rather than a certified optimum. Increasing this set to 4,096 changed the plotted medians by at most 0.006. Candidate construction, bootstrap strata, and validation checks appear in \cref{app:reproducibility}.
\begin{figure}[t]
\centering
\includegraphics[width=0.82\textwidth]{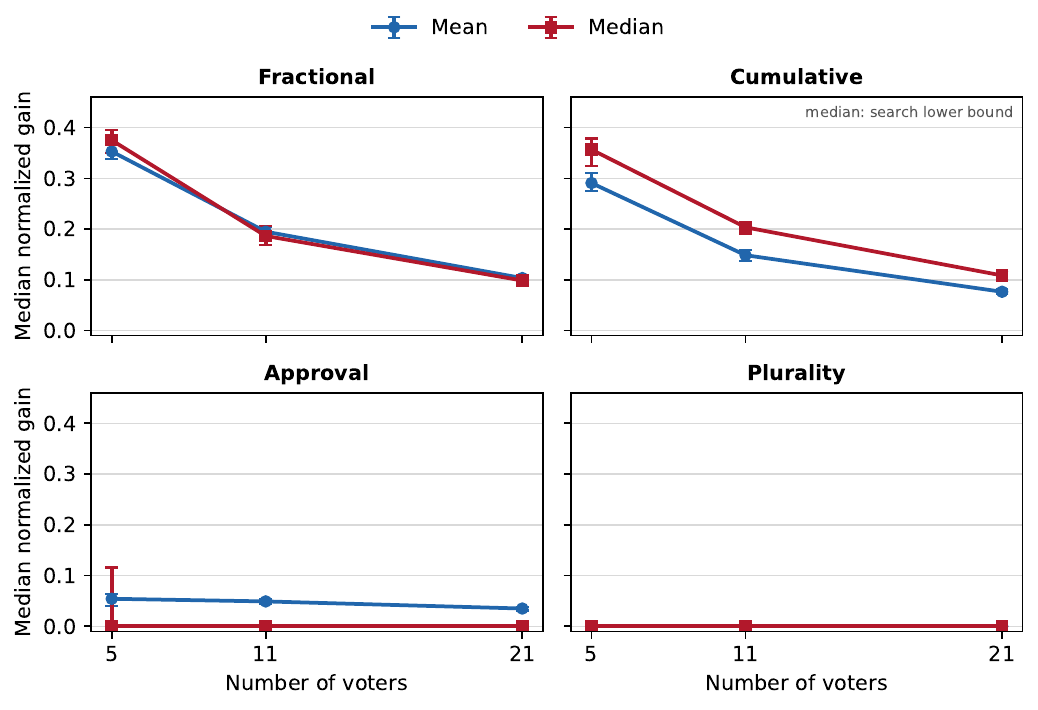}
\caption{Median normalized unilateral gain from \cref{eq:gain}; error bars are stratified 95\% bootstrap intervals over 960 instances per point. Cumulative-median is a search lower bound; all other curves use exact best responses. The vertical axis is truncated at 0.46.}
\label{fig:manipulation-gain}
\end{figure}
\subsection{Results}
For fractional reports, median gain decreases from \(0.353\) to \(0.195\) to \(0.103\) under the mean as \(n\) increases, and from \(0.375\) to \(0.186\) to \(0.099\) under the median. The cumulative-mean medians decrease from \(0.291\) to \(0.148\) to \(0.076\); the cumulative-median search lower bounds are \(0.357\), \(0.204\), and \(0.109\). Reaching the designated voter's ideal vector occurs in fewer than 2\% of evaluations at every continuous-domain point. Approval-mean medians are \(0.054\), \(0.049\), and \(0.035\), whereas approval-median and both plurality curves have median zero. Beneficial deviations are nevertheless common: as the electorate grows, their rate rises from \(64.3\%\) to \(79.6\%\) under approval-mean, and falls from \(49.8\%\) to \(41.3\%\) to \(27.4\%\) under approval-median. Thus prevalence and magnitude can move in opposite directions. \Cref{app:reproducibility} contains additional experimental details and the search-sensitivity check; \cref{tab:experiment-full} reports the full grouped results. Approval RC is NP-hard under both aggregators, yet beneficial deviations are common in the generated instances. Plurality RC is polynomial-time solvable, yet its median gain is zero. The difficulty of reaching a specified vector, the frequency of improving reports, and the size of the improvement are separate properties.

\subsection{Optimism Retro Funding 4}\label{sec:rf4}
We repeated the cumulative-report experiment on the 108 public ballots and the values of 230 projects on 16 metrics from Retro Funding~4~\cite{oso2024ballotbox}. We normalized each ballot and each metric column to sum to one and ignored the open-source multiplier. For each $n\in\{5,11,21\}$ we sampled 960 panels, choosing one voter at random in each; we also evaluated every voter in the full electorate. Using linear and mixed-integer programming, we obtained numerically certified best responses for both rules. Median gains for $n=5,11,21,108$ were $0.128,0.065,0.035,0.007$ under the mean and $0.327,0.146,0.065,0.021$ under the median. In the full electorate, 107 of 108 voters could benefit under the mean, compared with 78 under the median, although the median gave a larger typical gain. No voter reached their ideal vector. Further details and the full results appear in \cref{app:rf4}.

\section{Interpretation and Limitations}\label{sec:discussion}
The possibilities for intervention depend on both the report domain and the aggregation rule. Under the mean, fractional and cumulative report choice and profile modification admit linear-programming formulations. Under the median, these problems remain tractable for fractional reports but become NP-hard for cumulative reports. Replication provides a different comparison: conserving cumulative mass or plurality support within clone groups preserves mean scores, whereas median scores can change. Two design lessons follow. If voters report numerical weights and disputed ballots should be easy to check, then use the mean, or the median with independent weights (fractional reports). If the metric list may contain duplicates, then a fixed budget (cumulative reports) with the mean is safe: when voters split their weight on a metric among its copies, no score changes.

Complexity and influence are separate properties. An efficiently computable report may yield little improvement, while beneficial deviations may occur frequently in a domain with NP-hard exact score reachability. For cumulative reports, the typical gain was larger under the median than under the mean at every electorate size, in both the synthetic and the Retro Funding~4 experiments.

Some features of the rules matter independently of computational complexity. Plurality-median has polynomial-time reachability problems partly because its aggregate has very limited support (\cref{lem:sparse-median}). With an odd number of voters, it assigns positive weight only to a metric with majority support; otherwise, all project scores are zero. With an even number, at most two metrics receive positive weight. This behavior may be unsuitable when the aim is to reflect a broader distribution of metric importance.

We took project values as fixed and truthful, and the published Retro Funding~4 ballots as the voters' true preferences, in order to isolate the effect of the reports and of the aggregation rule. Several extensions would bring the model closer to deployed systems: preferences over allocations, together with the normalization and caps used by Optimism (\cref{rem:median-order}); uncertain or strategically reported project values; and ranking, threshold, and approximate-reachability objectives. Other natural questions are the complexity of finding a profitable deviation, the statistical robustness of the rules to outliers~\cite{huber2009robust}, and aggregation rules beyond mean and median. The one-voter hardness reductions already apply to general per-coordinate OWA operators; understanding their behavior with several voters remains open.
\section*{Acknowledgments}
We are especially grateful to Muhammad Idrees and Angela Kreitenweis for their help in developing the initial idea for this work and its motivation. The first and third authors also thank the Camino de Santiago, where this work began.
\appendix
\section{Proof Index}\label{app:proof-index}
\begin{table}[H]
\caption{Proof index for the 32 cases in the complexity table. Each entry refers to a complete proof in this version.  RC: report choice; MS: metric selection; MR: metric replication; PM: profile modification.}
\label{tab:proof-index}
\centering\small
\begin{tabular}{@{}llcc@{}}
\toprule
Report domain & Intervention & Mean (proof) & Median (proof) \\
\midrule
\multirow{4}{*}{Fractional} & RC & P (\ref{prop:mean-lp}) & P (\ref{thm:fractional-median}) \\
 & MS & NP-hard (\ref{thm:x3c-hardness}) & NP-hard (\ref{thm:x3c-hardness}) \\
 & MR & NP-hard (\ref{thm:x3c-hardness}) & NP-hard (\ref{thm:x3c-hardness}) \\
 & PM & P (\ref{prop:mean-lp}) & P (\ref{thm:fractional-median}) \\
\midrule
\multirow{4}{*}{Cumulative} & RC & P (\ref{prop:mean-lp}) & NP-hard (\ref{thm:cumulative-median}) \\
 & MS & NP-hard (\ref{thm:cumulative-ms}) & NP-hard (\ref{thm:cumulative-ms}) \\
 & MR & Invariant (\ref{thm:mean-clone-invariance}) & NP-hard (\ref{thm:cumulative-median}) \\
 & PM & P (\ref{prop:mean-lp}) & NP-hard (\ref{thm:cumulative-median}) \\
\midrule
\multirow{4}{*}{Approval} & RC & NP-hard (\ref{thm:x3c-hardness}) & NP-hard (\ref{thm:x3c-hardness}) \\
 & MS & NP-hard (\ref{thm:x3c-hardness}) & NP-hard (\ref{thm:x3c-hardness}) \\
 & MR & NP-hard (\ref{thm:x3c-hardness}) & NP-hard (\ref{thm:x3c-hardness}) \\
 & PM & NP-hard (\ref{thm:x3c-hardness}) & NP-hard (\ref{thm:x3c-hardness}) \\
\midrule
\multirow{4}{*}{Plurality} & RC & P (\ref{prop:plurality-mean-rc}) & P (\ref{thm:plurality-median}) \\
 & MS & NP-hard (\ref{thm:x3c-hardness}) & P (\ref{thm:plurality-median}) \\
 & MR & Invariant (\ref{thm:mean-clone-invariance}) & P (\ref{thm:plurality-median}) \\
 & PM & NP-hard (\ref{thm:supp-plur-mean-hard}) & P (\ref{thm:plurality-median}) \\
\bottomrule
\end{tabular}
\end{table}

\section{Additional Polynomial-Time Algorithms}\label{app:polynomial}

\subsection{Mean Aggregation}

\begin{proposition}
\label{prop:mean-lp}
Under mean aggregation, fractional report choice, cumulative report choice, fractional profile modification, and cumulative profile modification are solvable in polynomial time.
\end{proposition}

\begin{proof}
For fractional report choice, introduce one variable \(x_f\in[0,1]\) for each coordinate of the designated report.  For every project \(p\), exact reachability is the linear equality
\[
 \sum_{f\in\Metrics}\left(
 \frac{\sum_{i\ne i^\star}\imp_i(f)+x_f}{n}
 \right)\val[p,f]=\target(p).
\]
Linear feasibility is polynomial.  Cumulative report choice adds \(\sum_f x_f=1\).

For profile modification, introduce \(x_{if}\) for every modified report entry and \(z_{if}\ge0\) satisfying
\[
 z_{if}\ge x_{if}-\imp_i(f),\qquad
 z_{if}\ge \imp_i(f)-x_{if}.
\]
Add \(\sum_{i,f}z_{if}\le B\), the project-score equalities, and the appropriate box constraints.  In the cumulative case also add \(\sum_f x_{if}=1\) for every voter.  These are rational linear programs of polynomial size.
\end{proof}

\begin{proposition}
\label{prop:plurality-mean-rc}
Plurality report choice under mean aggregation is solvable in polynomial time.
\end{proposition}

\begin{proof}
Precompute the other voters' contribution to each project. The designated voter has exactly \(k\) admissible unit-vector reports. Adding each candidate column divided by \(n\) and comparing with \(\target\) takes \(O(km)\) arithmetic operations after this preprocessing.
\end{proof}

\section{Additional Hardness Results}\label{app:hardness}

Numerical reductions scale their source values to keep all value-matrix entries in \([0,1]\); incidence reductions use binary entries.  Thus every value-matrix entry lies in \([0,1]\).  Project scores themselves need not lie in \([0,1]\), because they sum contributions from several metrics.

The shared binary-value X3C reductions, including plurality--mean metric selection, are proved in \cref{thm:x3c-hardness}. The following additional numerical reductions show that several cases remain hard even with one project. Reducing from a weakly NP-hard source establishes NP-hardness, but does not by itself rule out strong NP-hardness of the target problem.

\subsection{Subset-Sum Reductions}

\begin{theorem}
Metric selection is NP-hard for fractional reports under mean and median aggregation, even with one voter and one project.
\end{theorem}

\begin{proof}
Reduce from \textsc{Subset Sum} with positive integers \(a_1,\ldots,a_k\) and target \(A\)~\cite{garey1979computers}.  Let \(H=\max\{A,\sum_i a_i\}\).  Create one project and metric \(f_i\) of value \(a_i/H\).  The single voter reports 1 on every metric.  Set the retention budget to \(k\) and the target score to \(A/H\).  Mean and median both return the single report.  A retained set reaches the target exactly when the corresponding integers sum to \(A\).
\end{proof}

\begin{theorem}
Report choice is NP-hard for approval reports under mean and median aggregation, even with one voter and one project.  The same holds for approval profile modification.
\end{theorem}

\begin{proof}
Use the same scaled metrics and target.  The single approval report selects a subset of metrics, so exact reachability is equivalent to \textsc{Subset Sum}.  For profile modification, start from the all-zero report and allow \(k\) report entries to change; every approval report is then reachable.  With one voter, mean and median coincide.
\end{proof}

\subsection{Replication via Unbounded Subset Sum}

\begin{theorem}
Metric replication is NP-hard for fractional and approval reports under both mean and median aggregation, even with one voter and one project.
\end{theorem}

\begin{proof}
Reduce from \textsc{Unbounded Subset Sum}, which asks whether nonnegative integers \(t_1,\ldots,t_k\) satisfy \(\sum_i t_ic_i=A\) for given positive integers \(c_1,\ldots,c_k,A\), and is weakly NP-hard~\cite{klein2022unbounded}.  Let \(H=\max_i c_i\).  Create metric \(f_i\) of value \(c_i/H\), and one voter who reports 1 on every metric.  The initial score is \(S_0=\sum_i c_i/H\).  A clone of \(f_i\) inherits report 1 and adds \(c_i/H\) to the score.  Set clone budget \(B=A\) and target \(S_0+A/H\).  Because all source numbers are positive integers, every representation of \(A\) uses at most \(A\) terms.  Thus clone multiplicities reach the target exactly when the source instance is positive.  Mean and median coincide for one voter.
\end{proof}

Cumulative metric selection is proved in \cref{thm:cumulative-ms}; approval metric selection is covered by \cref{thm:x3c-hardness}.

\subsection{Plurality under Mean Aggregation}

\begin{theorem}
\label{thm:supp-plur-mean-hard}
Under plurality elicitation and mean aggregation, metric selection is NP-hard even with one project, and profile modification is NP-hard.
\end{theorem}

\begin{proof}
For metric selection, reduce from \textsc{Subset Sum} with positive integers \(a_1,\ldots,a_r\) and target \(A\)~\cite{garey1979computers}.  Choose \(H\ge\max\{A,\sum_j a_j\}\).  Create one metric \(f_j\) and one voter \(j\) per integer; voter \(j\) selects \(f_j\), whose value on the sole project is \(a_j/H\).  Set the retention budget to \(r\) and the target to \(A/(rH)\).  Because a vote on an omitted metric is dropped while the mean denominator remains the original number \(r\) of voters, retaining a set \(S\) yields score
\[
 \frac{1}{rH}\sum_{j\in S}a_j.
\]
Consequently, the target is reachable exactly when the source instance has a subset summing to \(A\).

For profile modification, reduce from \textsc{Exact Cover by 3-Sets}~\cite{garey1979computers}.  Let \(X\) contain \(3q\) elements and let \(\mathcal C\) be a collection of triples.  Create one project \(p_x\) per element, one metric \(f_C\) per triple, and a dummy metric \(d\).  Set \(\val[p_x,f_C]=1\) exactly when \(x\in C\), and give \(d\) value zero on every project.  Create \(q\) voters initially selecting \(d\), use changed-voter budget \(q\), and set every target project score to \(1/q\).

If an exact cover exists, move the \(q\) voters to its \(q\) set metrics.  Conversely, reaching score \(1/q\) on every element project means that exactly one selected set contains each element.  Summing these incidences over the \(3q\) element projects shows that exactly \(q\) non-dummy votes are used, because every selected set metric contributes three incidences.  Their selected triples therefore form an exact cover.  The reduction has polynomial size.
\end{proof}

\section{Empirical Reproducibility Details}\label{app:reproducibility}

The independent generator draws every project--metric value from \(\mathrm{Beta}(2,2)\).  The correlated generator assigns metrics, in randomly shuffled round-robin order, to \(\min\{3,k\}\) clusters.  Each project receives one \(\mathrm{Beta}(2,2)\) factor per cluster plus independent Gaussian noise of standard deviation \(0.08\), clipped to \([0,1]\).  Voter weights are symmetric Dirichlet draws with the concentration reported in the main text.  Reusing the latent profile and designated voter across report domains makes the comparisons paired.

The experiment in the main text uses an independent random stream for the synthetic instances and a stream indexed by the instance identifier for the cumulative-median candidate search.  Thus changing the search budget does not change any generated value matrix, latent profile, or designated voter.  For every instance, the truthful report is included among the admissible candidates, and the recorded best distance is capped by the truthful distance; numerical noise therefore cannot create a negative gain.

For mean aggregation, fixing the other reports gives a project-score vector of the form \(b+Ax\), where \(x\) is the designated report, \(A=\val/n\), and \(b\) is the other voters' contribution.  Fractional and cumulative best responses minimize
\[
 \|b+Ax-\score_i\|_1
\]
by introducing \(u_p\ge0\), minimizing \(\sum_pu_p\), and imposing
\[
 u_p\ge b_p+(Ax)_p-\score_i(p),\qquad
 u_p\ge \score_i(p)-b_p-(Ax)_p
\]
for every project.  The cumulative program adds \(\sum_f x_f=1\).  For fractional-median RC, the attainable aggregate-coordinate intervals from the main text are independent, so the same linearization is applied directly to the aggregate vector with those interval bounds.  Approval and plurality reports are enumerated, which requires at most \(2^8=256\) and \(8\) candidates, respectively, on the experimental grid.

For cumulative report choice under the median, the 1,024-report candidate set includes the truthful report, the uniform report, and every unit vector (the vertices of the probability simplex).  The remaining candidates are split as evenly as possible among symmetric Dirichlet distributions with concentration parameters \(0.15,0.5,1,2,\) and \(5\).  This mixes reports near the simplex boundary with more diffuse reports.  Because this procedure does not certify the optimum, its reported gain is a lower bound.  Repeating the complete experiment with 4,096 candidates changed the median gains under cumulative-median aggregation from \((0.357,0.204,0.109)\) to \((0.362,0.205,0.110)\) for \(n=(5,11,21)\), respectively.  This check supports numerical stability of the plotted lower bounds.  The theoretical decision problem is NP-hard by Theorem~\ref{thm:cumulative-median}; the candidate search is retained only as the experimental best-response procedure and does not certify the optimum.

\Cref{tab:experiment-full} gives the complete grouped results from the archived synthetic experiment. For completeness, the median gains reported in the main figure are \((0.353,0.195,0.103)\) for fractional-mean, \((0.375,0.186,0.099)\) for fractional-median, \((0.291,0.148,0.076)\) for cumulative-mean, and \((0.357,0.204,0.109)\) for the cumulative-median search lower bound, ordered by \(n=(5,11,21)\).  Approval-mean medians are \((0.054,0.049,0.035)\); approval-median and both plurality curves have median zero.  Beneficial-deviation rates for approval-mean rise from \(64.3\%\) to \(79.6\%\), while approval-median rates are \((49.8\%,41.3\%,27.4\%)\).  Observed ideal-vector hits occur in fewer than 2\% of evaluations at every continuous-domain point; cumulative-median hits refer only to the searched reports.

Before the complete run, each linear-programming routine was checked on random two-metric instances against a dense grid of candidate reports.  The linear-programming solution was never worse than the grid optimum, and cumulative solutions were checked for non-negativity and a coordinate sum of one.  The plotted 95\% percentile intervals use 1,000 bootstrap resamples within each \((k,m,\alpha,\text{value generator})\) stratum.  The accompanying reproducibility files contain the experiment script, row-level outcomes, and grouped summaries. The script records the parameter grid and seed and generates both PDF and PNG versions of the figure.

\begin{table}[H]
\centering
\small
\caption{Complete grouped synthetic-experiment results (960 evaluations per row). The interval is the stratified 95\% bootstrap interval for the median gain. Beneficial and ideal denote the percentage of evaluations with positive gain and with the ideal score vector reached, respectively. Cumulative median (*) reports a search lower bound.}
\label{tab:experiment-full}
\begin{tabular}{llrrrrrr}
\toprule
Domain & Rule & $n$ & Median & 95\% interval & Mean & Beneficial (\%) & Ideal (\%)\\
\midrule
Approval & mean & 5 & 0.054 & [0.041, 0.064] & 0.111 & 64.3 & 0.6\\
Approval & mean & 11 & 0.049 & [0.043, 0.054] & 0.082 & 73.2 & 0.0\\
Approval & mean & 21 & 0.035 & [0.031, 0.038] & 0.059 & 79.6 & 0.0\\
Approval & median & 5 & 0.000 & [0.000, 0.116] & 0.250 & 49.8 & 22.7\\
Approval & median & 11 & 0.000 & [0.000, 0.000] & 0.191 & 41.2 & 11.1\\
Approval & median & 21 & 0.000 & [0.000, 0.000] & 0.124 & 27.4 & 3.9\\
\midrule
Cumulative & mean & 5 & 0.291 & [0.276, 0.311] & 0.345 & 100.0 & 2.0\\
Cumulative & mean & 11 & 0.148 & [0.137, 0.159] & 0.186 & 100.0 & 0.3\\
Cumulative & mean & 21 & 0.076 & [0.072, 0.081] & 0.106 & 100.0 & 0.2\\
Cumulative & median* & 5 & 0.357 & [0.324, 0.379] & 0.357 & 93.6 & 0.7\\
Cumulative & median* & 11 & 0.204 & [0.190, 0.212] & 0.231 & 94.9 & 0.0\\
Cumulative & median* & 21 & 0.109 & [0.101, 0.117] & 0.136 & 94.8 & 0.0\\
\midrule
Fractional & mean & 5 & 0.353 & [0.338, 0.365] & 0.373 & 100.0 & 0.0\\
Fractional & mean & 11 & 0.195 & [0.186, 0.205] & 0.221 & 100.0 & 0.0\\
Fractional & mean & 21 & 0.103 & [0.097, 0.109] & 0.128 & 100.0 & 0.0\\
Fractional & median & 5 & 0.375 & [0.350, 0.395] & 0.382 & 94.7 & 0.8\\
Fractional & median & 11 & 0.186 & [0.168, 0.206] & 0.231 & 92.4 & 0.1\\
Fractional & median & 21 & 0.099 & [0.088, 0.108] & 0.140 & 93.5 & 0.0\\
\midrule
Plurality & mean & 5 & 0.000 & [0.000, 0.000] & 0.006 & 11.5 & 0.0\\
Plurality & mean & 11 & 0.000 & [0.000, 0.000] & 0.003 & 12.1 & 0.0\\
Plurality & mean & 21 & 0.000 & [0.000, 0.000] & 0.002 & 13.5 & 0.0\\
Plurality & median & 5 & 0.000 & [0.000, 0.000] & 0.225 & 44.2 & 22.6\\
Plurality & median & 11 & 0.000 & [0.000, 0.000] & 0.055 & 11.8 & 9.5\\
Plurality & median & 21 & 0.000 & [0.000, 0.000] & 0.018 & 3.8 & 2.9\\
\bottomrule
\end{tabular}
\end{table}

\subsection{Optimism Retro Funding 4}\label{app:rf4}
We use the anonymized RF4 ballot export and the original project-by-metric matrix published by Open Source Observer~\cite{oso2024ballotbox}.\footnote{\url{https://github.com/opensource-observer/insights/tree/main/analysis/optimism/retrofunding4/data}; the metric matrix and ballot weights agree with the official calculator inputs at \url{https://github.com/ethereum-optimism/op-analytics/tree/main/rpgf/rpgf4/data}.} The data contain 108 ballots, 16 metrics and 230 projects, with no missing metric values. We set unselected metric weights to zero and renormalize the reported percentages to sum to one (correcting slight rounding discrepancies in the export). Project values are divided by the sum of their respective metric column over all 230 projects, as in the initial metric-share calculation used by RF4. We treat the reported weights as reference preferences and do not apply the open-source multiplier, allocation caps or subsequent normalization. These steps give a common fixed value matrix for our two aggregation rules, not the actual RF4 allocation procedure.

For each $n\in\{5,11,21\}$, we independently draw 960 uniformly random subsets of $n$ distinct voters and choose the designated voter uniformly within each subset. Both rules use the same sampled panels and designated voters. For $n=108$ we use the full profile and consider each voter in turn. We use seed 20270826 and separate random streams for panel selection, candidate search and bootstrap resampling. The sampled-panel intervals in \cref{tab:rf4-full} are conditional on the observed RF4 data and use 1,000 percentile-bootstrap resamples of the panel evaluations; the full-electorate results are descriptive.

We solve the mean case by the linear program above. For the median case, fixing the other reports gives an aggregate of the form $w_f=b_f+\gamma\min\{U_f,\max\{L_f,x_f\}\}$ for every metric, where $x$ is the designated report. For odd $n=2q+1$, $b_f=0$, $\gamma=1$, and $L_f,U_f$ are the $q$th and $(q+1)$st order statistics among the other reports. For even $n=2q$, $\gamma=1/2$, $b_f$ is half the $q$th order statistic, and $L_f,U_f$ are the $(q-1)$st and $(q+1)$st order statistics. We minimize the $L_1$ score distance as above, with $\sum_f x_f=1$, using a mixed-integer program: for each nonconstant interval, three binary variables select the cases $x_f\le L_f$, $L_f\le x_f\le U_f$, and $x_f\ge U_f$. In these cases the clamped value is $L_f$, $x_f$, and $U_f$, respectively. The case constraints can be imposed with big-$M$ inequalities with $M=1$ since all weights lie in $[0,1]$. Constant intervals require no binary variables. All 2,988 median evaluations were certified optimal up to solver tolerance, and the resulting reports were independently evaluated. The 1,024- and 4,096-candidate searches yield median-gain lower bounds of $(0.237,0.128,0.062,0.021)$ and $(0.267,0.138,0.064,0.021)$, respectively, in the order $n=(5,11,21,108)$.

\begin{table}[htbp]
\centering
\small
\caption{RF4 results for cumulative reports. There are 960 sampled-panel evaluations per rule and size, or 108 designated-voter evaluations for the full electorate. Intervals are 95\% bootstrap intervals for the median gain; beneficial is the percentage of voters with a positive gain. No designated voter reached their ideal vector.}
\label{tab:rf4-full}
\begin{tabular}{rlrrrr}
\toprule
$n$ & Rule & Median gain & 95\% interval & Mean gain & Beneficial (\%)\\
\midrule
5 & mean & 0.128 & [0.120,0.135] & 0.154 & 99.5\\
5 & median & 0.327 & [0.308,0.339] & 0.321 & 99.6\\
11 & mean & 0.065 & [0.060,0.069] & 0.079 & 98.8\\
11 & median & 0.146 & [0.137,0.156] & 0.156 & 96.9\\
21 & mean & 0.035 & [0.032,0.038] & 0.043 & 99.3\\
21 & median & 0.065 & [0.061,0.070] & 0.072 & 90.3\\
108 & mean & 0.007 & -- & 0.009 & 99.1\\
108 & median & 0.021 & -- & 0.020 & 72.2\\
\bottomrule
\end{tabular}
\end{table}

\bibliographystyle{plain}
\bibliography{references}
\end{document}